\documentclass[12pt,english,aps,manuscript]{article}
\usepackage[T1]{fontenc}
\usepackage[latin9]{inputenc}
\usepackage{amsmath}
\usepackage{amssymb}
\usepackage[numbers]{natbib}
\usepackage{babel}
\begin{document}
\begin{center}
\textbf{\Large{}On the derivation of Stochastic Inflation from QFT}{\Large\par}
\par\end{center}

\begin{flushleft}
\vspace{0.3cm}
\par\end{flushleft}

\begin{center}
{\large{}S. P. de Alwis$^{\dagger}$ }{\large\par}
\par\end{center}

\begin{center}
Physics Department, University of Colorado, \\
 Boulder, CO 80309 USA 
\par\end{center}

\begin{center}
\vspace{0.3cm}
 
\par\end{center}

\begin{center}
\textbf{Abstract} 
\par\end{center}

\vspace{0.3cm}

\smallskip{}
\vspace{0.3cm}
 We review the derivation of the Fokker-Planck (FK) equation from
the Langevin equation and its application to stochastic cosmology,
leading to the Starobinsky equation. Then we present a derivation
of the latter from QFT which is close to the Langevin to FK derivation.
We argue that contrary to many discussions in the literature the equation
makes sense only for the zero mode (of a scalar field) during inflation,
since there is a clear separation between this mode which reflects
the background homogeneity and isotropy, and the fluctuations (which
break these symmetries). 
\begin{center}
\vspace{0.3cm}
 
\par\end{center}

\vfill{}

$^{\dagger}$ dealwiss@colorado.edu

\eject

\section{Introduction}

Stochastic cosmology and in particular the equation for the infra-red
modes derived by Starobinsky (\citep{Starobinsky:1994bd} and references
therein), has had a long history. In particular, it seems to offer
a way of going beyond cosmological perturbation theory to understand
the structure of cosmological correlation functions at late times.
For instance it has been used to discuss the very important question
of whether primordial black holes can be created in sufficient abundance
to account for (at least part of) dark matter, and as seeds for the
generation of large supermassive black holes\footnote{See \citep{Vennin:2020kng} for a review.}.

The original derivation was based on assuming that the long modes
(defined below), of cosmological perturbations satisfy a classical
equation perturbed by short modes that are treated as a stochastic
noise affecting the equations for the long modes, as in the classic
discussion of Brownian motion begun by Einstein in 1905 and further
developed subsequently by many authors \footnote{For a recent review see \citep{Calzetta:2008iqa}.}.
In Starobinsky's argument the long modes play the role of the Brownian
particles (such as pollen) and the short modes are the molecules of
the fluid which exert a stochastic force on the motion of the pollen
particles. The resulting equation of motion is the so-called Langevin
equation. From this one can then derive an equation (the Fokker-Planck
equation) for the time rate of change of the probability density for
the position of the particle. The corresponding Fokker-Planck equation
in cosmology is the Starobinsky equation, which gives the time derivative
of the probability density for the long modes.

The original derivation of the equation is statistical. However the
inflationary perturbations in cosmology are expected to be of quantum
mechanical origin, and the corresponding correlation functions, power
spectrum, bi-spectrum, etc., are treated in (perturbative) quantum
field theory (QFT) on a inflationary background. This has motivated
a large literature on finding a systematic derivation in QFT of this
equation\footnote{The earliest such discussion that the author is aware of is \citep{Burgess:2014eoa}.
The current work is related to the discussions in \citep{Gorbenko:2019rza}.
For other approaches see for example \citep{Baumgart:2019clc} and
\citep{Li:2025azq}. For arguments using an exact renormalization
group equation see \citep{Cespedes:2023aal}, \citep{Green:2025hmo}
and \citep{Cespedes:2026fdp}. The papers \citep{Burgess:2015ajz}
and \citep{Cohen:2021fzf} used a master equation approach to calculate
corrections to the Starobinsky equation. This is just a representative
sample of a large body of work, for a more comprehensive list of references
see \citep{Cespedes:2026fdp}.}. The purpose of the present note is firstly to highlight the connection
between the original original stochastic derivation and those coming
from QFT. We then argue that the equation that is derived actually
only applies to the zero mode of the inflationary fluctuations. For
modes just below and just above Strorobinsky's cut off $\epsilon aH$
with $\epsilon\ll1$ but non-zero, it is unclear why one should treat
the former non-perturbatively and the latter perturbatively.We also
discuss how to formulate a possible way to systematically address
corrections and incorporate spatial dependency of the fluctuations.
We believe that the discussion presented here is the most direct and
simplest QFT argument for this equation, and avoids unnecessarily
complicated digressions. In an appendix we highlight the differences
with \citep{Gorbenko:2019rza} whose formulation is used as the starting
point of our derivation.

\section{Langevin to Fokker-Planck}

Let us first discuss the derivation of the (Fokker-Planck) FK equation
from Langevin dynamics, following the account in chapter 2 of \citep{Calzetta:2008iqa}.
The Langevin equation for a dynamical variable $X(t)$ subject to
a deterministic force $\Gamma\left(X\left(t\right),t\right)$ coming
from Hamiltonian dynamics, and a noise term $\xi$, is
\begin{equation}
\frac{dX}{dt}+\Gamma\left(X\left(t\right),t\right)=\xi.\label{eq:L}
\end{equation}
Here we take $\xi$ to be Gaussian distributed, with 
\begin{equation}
<\xi(t),\xi(t')>=s^{2}\left(t,t'\right).\label{eq:xixi}
\end{equation}
The probability density for $X(t)$ having the value $x$ is,

\begin{equation}
\rho(x,t)=<\delta\left(X\left(t\right)-x\right)>.\label{eq:rho}
\end{equation}
So we have for the time derivative 
\begin{align}
\frac{\partial\rho}{\partial t} & =<\frac{\partial X}{\partial t}\frac{\partial}{\partial X}\delta\left(X\left(t\right)-x\right)>=-\frac{\partial}{\partial x}<\frac{\partial X}{\partial t}\delta\left(X\left(t\right)-x\right)>\nonumber \\
 & =\frac{\partial}{\partial x}\left\{ \Gamma\left(x,t\right)\rho(x,t)-<\xi(t)\delta\left(X\left(t\right)-x\right)>\right\} .\label{eq:rhodot1}
\end{align}
In the second line we used (\ref{eq:L}). To deal with the second
term in parentheses above we use the identity (valid for Gaussian
correlations)\footnote{This is called Novikov's identity in \citep{Calzetta:2008iqa}. It
can be derived by using the expansion $F[\xi_{0}+\xi]=\sum_{n=0}^{\infty}\frac{1}{n!}\left(\int dt'\xi(t')\frac{\delta}{\delta\xi_{0}(t')}\right)^{n}F\left[\xi_{0}\right]$
and assuming Gaussian correlations.},
\begin{equation}
<\xi(t),F[\xi_{0}+\xi]>=\int dt'<\xi(t),\xi(t')><\frac{\delta}{\delta\xi(t')}F[\xi_{0}+\xi]>.\label{eq:Novikov}
\end{equation}

So the second term inside the curly brackets in (\ref{eq:rhodot1})
becomes
\begin{align*}
 & <\xi(t)\delta\left(X\left(t\right)-x\right)>=\int dt'<\xi(t),\xi(t')><\frac{\partial X}{\partial\xi(t')}\frac{\partial}{\partial X}\delta\left(X\left(t\right)-x\right)>\\
 & =-\frac{\partial}{\partial x}\int dt's^{2}\left(t,t'\right)<\frac{\partial X}{\partial\xi(t')}\delta\left(X\left(t\right)-x\right)>
\end{align*}

Thus we have,
\begin{equation}
\frac{\partial\rho}{\partial t}=\frac{\partial}{\partial x}\left(\Gamma\left(x,t\right)\rho(x,t)\right)+\frac{\partial^{2}}{\partial x^{2}}\int^{t}dt's^{2}\left(t,t'\right)<\frac{\partial X}{\partial\xi(t')}\delta\left(X\left(t\right)-x\right)>.\label{eq:rhodot2}
\end{equation}
This simplifies if the noise is white, 
\begin{equation}
<\xi(t),\xi(t')>=s^{2}\left(t,t'\right)=\sigma^{2}(t)\delta\left(t-t'\right).\label{eq:white}
\end{equation}
Then the time integral on the RHS of (\ref{eq:rhodot2}) becomes\footnote{\label{fn:The-factor-of}The factor of $1/2$ comes from setting $\theta(0)=1/2$
. See Appendix for justification of this by defining regularized distributions.} $\frac{1}{2}\sigma^{2}(t)<\frac{\partial X}{\partial\xi(t)}\ldots>.$
Now let us write the solution to (\ref{eq:L}) as 
\[
X(t)=X_{h}(t)+\int^{t}\xi(t')dt',
\]
where $X_{h}$ solves the Hamiltonian evolution in the absence of
noise, and so is independent of $\xi$. From this we have $\frac{\partial X(t)}{\partial\xi(t')}=1$
for $t'<t$. Taking the limit $t'\rightarrow t$ and substituting
in (\ref{eq:rhodot2}) we finally have the Fokker-Planck equation
\begin{equation}
\frac{\partial\rho}{\partial t}=\frac{\partial}{\partial x}\left(\Gamma\left(x,t\right)\rho(x,t)\right)+\frac{1}{2}\sigma^{2}(t)\frac{\partial^{2}}{\partial x^{2}}\rho(x,t)\label{eq:FK}
\end{equation}

\section{Cosmology - Starobinsky's argument\label{sec:Cosmology---Starobinsky's}}

The derivation of stochastic cosmology (see \citep{Starobinsky:1994bd}
and references therein) proceeds by identifying the stochastic variable
in the previous section with the quantum fluctuations of a scalar
field in the inflationary background. The equation of motion for a
scalar field in a flat FRW cosmology is (with $\dot{*}:=d*/dt$),
\begin{equation}
\ddot{\phi}+3H\dot{\phi}-\frac{1}{a^{2}}\nabla^{2}\phi=-\frac{dV\left(\phi\right)}{d\phi}.\label{eq:phieom}
\end{equation}
The spatially flat background metric was taken to be 
\begin{equation}
ds^{2}=-dt^{2}+a^{2}\left(t\right)d{\bf x}^{2}\label{frw}
\end{equation}
with $H=\dot{a}/a$ and the spatial metric $\delta_{ij}$.

Starobinsky's argument \citep{Starobinsky:1994bd} is that for low
energy modes\footnote{Our Fourier conventions are $\phi({\bf x},t)=\int\frac{d^{3}k}{(2\pi)^{3}}e^{i{\bf k.x}}\tilde{\phi}({\bf k},t)$,
$\tilde{\phi}({\bf k},t)=\int d^{3}{\bf x}e^{-i{\bf k.x}}\phi(x)$.
But in the body of the text will will (mostly) use the same symbol
$\phi$ for both the field and its Fourier conjugate with the argument
of the field ${\bf x}$ or ${\bf k}$, determining which is which
.} $\phi({\bf k},t)=\int d^{3}{\bf x}e^{-i{\bf k.x}}\phi(x),k=|{\bf k}|<\epsilon aH,\,\epsilon\ll1$,
the field behaves like a classical field satisfying the above equation
of motion, albeit subject to a stochastic force as in the RHS of eqn.
(\ref{eq:L}). This is determined by the quantum fluctuations of the
high energy modes ($k\ge\epsilon aH).$These are treated as effectively
massless modes that are quantized. Thus we take 
\begin{align}
\phi({\bf k},\eta) & =\nu_{k}(\eta)a_{{\bf k}}+\nu_{{\bf k}}^{*}(\eta)a_{-{\bf k}}^{*},\label{eq:phik}\\
\nu_{k}\left(\eta\right) & =\frac{1}{2k^{3}}\left(\frac{k}{a}+iH\right)e^{-ik\eta}\label{eq:nuk}\\
\left[a_{{\bf k}},a_{{\bf k'}}^{*}\right] & =\delta\left({\bf k}-{\bf k}'\right),\left[a_{{\bf k}},a_{{\bf k'}}\right]=0,\,a_{{\bf k}}|0>=0\label{eq:ak}
\end{align}
Here $\eta$ is conformal time with $d\eta/dt=a(t)^{-1},$which for
constant $H$ gives $\eta=-1/aH+\text{{\rm constant }}$ and $|0>$
is the free particle vacuum state. A straightforward calculation then
gives for the autocorrelation function,
\[
<\phi^{2}>_{0}=\int\frac{dk}{4\pi^{2}k}\left(\left(\frac{k}{a}\right)^{2}+H^{2}\right)
\]
This is clearly divergent both in the UV (as in flat Minkowski space)
and in the IR (peculiar to dS). Let us however calculate the time
derivative with a window function $\Omega(k/a)$ such that $\Omega\rightarrow0,\,k/a\rightarrow\infty$
and $\Omega_{\Lambda}\rightarrow1$ for $k/a\rightarrow\epsilon H\ll H.$
Starobinsky considers modes with $k\ge\Lambda:=\epsilon aH$ to be
the UV modes that can be treated as having Gaussian correlations like
$\xi$ in (\ref{eq:L}). 

So we identify $\dot{\phi}_{UV}=-\xi$ for the UV modes with $k/a\ge\epsilon H.$Then
we have
\begin{align}
\partial_{t} & <\phi^{2}>_{\Omega}=Ha\partial_{a}\int_{k_{0}<\Lambda}^{\infty}\frac{dk}{4\pi^{2}k}\left\{ \left(\left(\frac{k}{a}\right)^{2}+H^{2}\right)\Omega(k/a)\right\} \nonumber \\
 & =-H\int_{k_{0}<\Lambda}^{\infty}\frac{dk}{4\pi^{2}k}k\partial_{k}\left(\left(\frac{k}{a}\right)^{2}+H^{2}\right)\Omega(k/a)=\frac{H^{3}}{4\pi^{2}}\left(\left(\frac{k_{0}}{aH}\right)^{2}+1\right)\nonumber \\
 & \simeq\frac{H^{3}}{4\pi^{2}}\label{eq:phi2dot}
\end{align}
This tells us that
\[
<\dot{\phi}_{UV}\phi_{UV}>=<\xi(t),\int^{t}\xi(t')dt'>\simeq\frac{1}{2}\frac{H^{3}}{4\pi^{2}}.
\]
The white noise eqn. (\ref{eq:white}) becomes (note we are using
$\int_{0}^{t}\delta\left(t-t'\right)dt'=\frac{1}{2}),$
\[
<\xi(t),\xi(t')>=\frac{H^{3}}{4\pi^{2}}\delta\left(t-t'\right).
\]
So $\sigma^{2}=\frac{H^{3}}{4\pi^{2}}$. Also in slow roll (i.e. $\ddot{\phi}\ll H\dot{\phi}$)
we have in eqn. (\ref{eq:L}) $\Gamma\rightarrow\frac{1}{3H}\frac{dV}{d\phi}$,
effectively ignoring spatial gradient terms . Then the Fokker-Planck
eqn.(\ref{eq:FK}) for cosmology becomes
\begin{equation}
\frac{\partial\rho\left(\phi,t\right)}{\partial t}=\frac{\partial}{\partial\phi}\left(\frac{1}{3H}\frac{dV}{d\phi}\rho(\phi,t)\right)+\frac{1}{8\pi^{2}}H^{3}\frac{\partial^{2}}{\partial\phi^{2}}\rho(\phi,t),\label{eq:staro}
\end{equation}
 which is Starobinsky's equation. For future reference we note that
the first term on the RHS is called the drift term and the second
the diffusion term. 

We emphasize that in effectively ignoring spatial gradients in Starobinsky's
argument, his stochastic inflation result above strictly speaking
applies only to the zero mode of the field $\phi$. This is what the
mathematics tell us even though it may appear from the verbal arguments
that the above applies to all low energy modes satisfying $k<\epsilon aH$.
For any non zero $k$ there would be an additional term in the above
equation! Furthermore there appears to be little justification for
treating modes just below $\Lambda:=\epsilon aH$ as satisfying the
interacting equation of motion, while modes just above are treated
as being free. We will discuss the issues involved here in the last
section of this paper.

\section{Stochastic Inflation from QFT}

From a QFT point of view the above discussion leaves much to be desired.
There is no clear justification for using classical equations of motion
for the low energy fields and the use of the Langevin equation. The
argument is certainly plausible but one should be able to derive it
from standard EFT methods in QFT.There have been several papers attempting
to do this but none of them highlight the issues that we address below.

As usual in the literature on this subject the universe is taken to
be homogeneous, isotropic, and spatially flat. Quantum field theory
is done in a FRW background with scale factor $a(t)$ and Hubble parameter
$H=d\ln a/dt$. We also have at least one scalar field $\phi$ having
a potential which can lead to an inflationary phase. $\phi$ may alternatively
represent a spectator field with the mechanism (field) responsible
for inflation being left unspecified. In order to avoid the complications
associated with the fact that the inflaton mixes with the scalar modes
of the graviton we will treat $\phi$ as a spectator field, as is
done in much of the literature discussing the QFT derivation of Starobinsky's
argument. The issues pointed out in this note will nevertheless be
relevant to that case (e.g. the curvature perturbation) as well.

Take the quantum state of the universe in this FRW background as pure
with a density operator $\rho(t)=|\Psi,t><\Psi,t|.$ Introduce a field
basis $|\phi>:=|\left\{ \phi\left({\bf k}\right)\right\} >$ where
we've written the field configuration $\phi$ in terms of its set
of three momentum space components. In the Schroedinger representation.
$\rho$ satisfies $(\dot{X}\equiv dX/dt$ $t$ being proper time in
the FRW metric), 
\begin{equation}
\dot{\rho}=-i\left[H,\rho\right]\label{eq:=00005Crhodot}
\end{equation}
Following \citep{Gorbenko:2019rza} we define the probability density
for low energy modes\footnote{One could use a window function to regularize the step function, but
at the end of the day one needs to get back to the distributions $\theta(x),\delta(x)$,
otherwise physical quantities will depend on the arbitrary size of
the window. See the Appendix for a discussion of regularization of
these distributions.} $\{\phi({\bf l})\}$ with $l=|{\bf l|}<\Lambda(t):=\epsilon a(t)H(t)$,

\begin{align}
P_{l}\left[\{\phi_{l}({\bf k}):k\le\Lambda\},t\right] & =\int\left[\prod_{{\bf k}}d\phi\left({\bf k}\right)\delta\left(\phi_{l}({\bf k})-\theta\left(\Lambda(t)-k\right)\phi({\bf k})\right)\right]<\left\{ \phi\left({\bf k}\right)\right\} |\rho|\left\{ \phi\left({\bf k}\right)\right\} >.\label{eq:P_l}
\end{align}
This is just the diagonal element of the reduced density matrix obtained
by tracing over the modes with $k>\Lambda$ and renaming the low energy
modes $k\le\Lambda$ as $\phi_{l}$.

Now taking the time derivative gives us two terms, one from the evolution
of $\rho$ and one from the time dependence of $\Lambda$.
\begin{align}
\dot{P_{l}}\left[\{\phi_{l}({\bf k}):k\le\Lambda\},t\right] & =\int\left[\prod_{{\bf k}}d\phi\left({\bf k}\right)\delta\left(\phi_{l}({\bf k})-\theta\left(\Lambda(t)-k\right)\phi({\bf k})\right)\right]<\left\{ \phi\left({\bf k}\right)\right\} |\dot{\rho}|\left\{ \phi\left({\bf k}\right)\right\} >\nonumber \\
 & -\int\prod_{{\bf k}}d\phi\left({\bf k}\right)\left(\int d^{3}k'\frac{\delta}{\delta\phi_{l}({\bf k}')}\delta\left(\Lambda-k'\right)\dot{\Lambda}\phi({\bf k}')\delta\left(\phi_{l}({\bf k})-\theta\left(\Lambda(t)-k\right)\phi({\bf k})\right)\right)\nonumber \\
 & <\left\{ \phi\left({\bf k}\right)\right\} |\rho|\left\{ \phi\left({\bf k}\right)\right\} >.\label{eq:Pldot}
\end{align}
Let us call the first term $\dot{P_{l}}\vert_{{\rm drift}}$ i.e.
the term which corresponds to the drift term in Starobinsky's eqn
(\ref{eq:staro}).

Now from the Schroedinger eqn. for $\Psi\left(\phi,t\right)=<\phi|\Psi>$
we have,
\begin{equation}
<\left\{ \phi\left({\bf k}\right)\right\} |\dot{\rho}|\left\{ \phi\left({\bf k}\right)\right\} >=\frac{i}{2a^{3}}\int d^{3}x\frac{\delta}{\delta\phi\left(x\right)}\left(\Psi^{*}\left[\phi,t\right]\frac{\delta}{\delta\phi\left(x\right)}\Psi\left[\phi,t\right]-\Psi\left[\phi,t\right]\frac{\delta}{\delta\phi\left(x\right)}\Psi^{*}\left[\phi,t\right]\right),\label{eq:rhodotSch}
\end{equation}
for a Hamiltonian 
\begin{equation}
{\cal H}\left[\phi,\pi\right]=\int d^{3}x\left\{ -\frac{1}{2a^{3}}\frac{\delta^{2}}{\delta\phi\left(x\right)^{2}}+\frac{a^{3}}{2}\frac{\left(\nabla\phi\right)^{2}}{a^{2}}+a^{3}V\left(\phi\right)\right\} .\label{eq:Hamiltonian}
\end{equation}
So far we have made no approximations.

Let us write $\Psi\left[\phi,t\right]=e^{iS\left[\phi,t\right]}$.
In general $S=S_{R}+iS_{I}$ will be complex. In the WKB approximation
$S\rightarrow S_{{\rm cl}}$ the action on a classical path (which
will be real unless the ``classical'' path is complex for instance
if it involves tunneling through a barrier, while $S_{I}$ comes from
the quantum fluctuations around it). Also $S_{{\rm cl}}=S\left[\phi_{{\rm cl}}\right]$
is a functional of the end point value of the classical field at time
$t$ (and also of the initial point at some time $t_{0}$). Then we
have from the Hamilton-Jacobi equation, $\frac{\partial}{\partial\phi({\bf x)}}S_{{\rm cl}}=a^{3}\pi_{{\rm cl}}\left({\bf x}\right)$.
Using this in (\ref{eq:rhodotSch}) gives us (since $<\left\{ \phi\left({\bf k}\right)\right\} |\rho|\left\{ \phi\left({\bf k}\right)\right\} >=P\left[\left\{ \phi\left({\bf k}\right)\right\} ,t\right]$)
\begin{equation}
\dot{P}\left[\phi,t\right]=-\int d^{3}x\frac{\delta}{\delta\phi\left(x\right)}\left(\pi_{{\rm cl}}\left[\phi\right]P\left[\phi\right]\right)=-\int d^{3}k'\frac{\delta}{\delta\phi\left({\bf k}'\right)}\left(\pi_{{\rm cl}},{\bf k}'\left[\phi\right]P\left[\left\{ \phi\left({\bf k}\right)\right\} ,t\right]\right).\label{eq:Pdot}
\end{equation}
Putting this into the first line of (\ref{eq:Pldot}) we have
\begin{align}
\dot{P_{l}}\vert_{{\rm drift}}=-\int\left[\prod_{{\bf k}}d\phi\left({\bf k}\right)\delta\left(\phi_{l}({\bf k})-\theta\left(\Lambda(t)-k\right)\phi({\bf k})\right)\right]\int d^{3}k\frac{\delta}{\delta\phi\left({\bf k}'\right)}\left(\pi_{{\rm cl}}\left[\phi,{\bf k}'\right]P\left[\phi,t\right]\right)\nonumber \\
=-\int d^{3}k\frac{\delta}{\delta\phi_{l}\left({\bf k}'\right)}\theta\left(\Lambda(t)-k'\right)\left(\pi_{{\rm cl}}({\bf k}')P_{l}\left[\phi_{l},t\right]\right).\label{eq:drift}
\end{align}
The last equation is true since the classical action is local, so
$\pi_{{\rm cl}}({\bf k}')=\dot{\phi}({\bf k}')$ is independent of
$k>\Lambda$, therefore the integral over $\phi({\bf k})$ just gives
$P_{l}$, after functional integration by parts and using the delta
function to replace derivatives with respect to $\phi$ with those
respect to $\phi_{l}$ for $k<\Lambda$. To get to the drift term
in (\ref{eq:staro}) we need to use the slow roll equation of motion. 

Taking the spatial Fourier transform of the latter, and replacing
$\tilde{\phi}({\bf k},t)$ by $\phi({\bf k},t)$ to be consistent
with the above notation, 
\begin{align}
3H\dot{\phi}\left({\bf k}\right)+\frac{{\bf k}^{2}}{a^{2}}\phi\left({\bf k}\right)+\int d^{3}x\frac{dV}{d\phi_{l}({\bf x})}e^{-i{\bf k}.{\bf x}} & =0.\label{eq:phieqnkspace}
\end{align}

Using this the drift term becomes 
\begin{align}
\dot{P_{l}}\left[\{\phi_{l}({\bf k}):k\le\Lambda\},t\right]\vert_{{\rm drift}} & =-\int d^{3}k'\frac{\delta}{\delta\phi_{l}\left({\bf k}'\right)}\theta\left(\Lambda(t)-k'\right)\pi_{{\rm cl}}\left({\bf k}'\right)P_{l}\left[\{\phi_{l}({\bf k}):k\le\Lambda\},t\right]\nonumber \\
 & =\frac{1}{3H}\int d^{3}k'\frac{\delta}{\delta\phi_{l}\left({\bf k'}\right)}\theta\left(\Lambda(t)-k'\right)\nonumber \\
 & \left(\frac{{\bf k'}^{2}}{a^{2}}\phi\left({\bf k'}\right)+\int d^{3}x\frac{dV}{d\phi_{l}({\bf x})}e^{-i{\bf k'}.{\bf x}}\right)P_{l}\left[\{\phi_{l}({\bf k}):k\le\Lambda\},t\right].\label{eq:drift-1}
\end{align}
In the last line we've used (\ref{eq:phieqnkspace}) after replacing
$\pi$ by $\dot{\phi}_{l}$.

Let us see now whether we can go beyond the leading semi-classical
approximation. From eqn. (\ref{eq:rhodotSch}) and the above representation
of the wave function we have
\begin{align*}
 & <\phi|\dot{\rho}|\phi>=\frac{i}{2a^{3}}\int d^{3}x\frac{\delta}{\delta\phi(x)}\left(2i\frac{\delta S_{R}}{\delta\phi\left(x\right)}\Psi^{*}\Psi[\phi]\right)\\
 & =-\int d^{3}k'\frac{\delta}{\delta\phi({\bf k}')}\left(\pi({\bf k}')P\left[\phi,t\right]\right).
\end{align*}
Here we defined the generalized momentum $\pi({\bf k}'):=\frac{1}{a^{3}}\frac{\delta S_{R}\left[\phi\right]}{\phi\left({\bf k}'\right)}$
in analogy with the classical approximation above. Inserting this
into the drift term for the IR modes eqn. (\ref{eq:Pldot}) we get
\begin{align}
\dot{P_{l}}\vert_{{\rm drift}} & =-\int d^{3}k'\frac{\delta}{\delta\phi_{l}\left({\bf k}'\right)}\theta\left(\Lambda(t)-k'\right)\int\left[\prod_{{\bf k}}d\phi\left({\bf k}\right)\delta\left(\phi_{l}({\bf k})-\theta\left(\Lambda(t)-k\right)\phi({\bf k})\right)\right]\nonumber \\
 & \left(\pi_{{\rm }}\left[\phi,{\bf k}'\right]P\left[\phi,t\right]\right).\label{eq:drift-4}
\end{align}
This is an exact equation but the problem is that the RHS cannot in
general be expressed in terms of $P_{l}$ (in order to get a closed
equation for it as in Starobinsky's equation)\footnote{See the Appendix for further discussion of this issue.}.
As seen earlier one can obtain this in the leading WKB approximation,
since $S_{{\rm cl}}$ is a local action (i.e. a space-time integral
of a local density). One can of course go beyond the leading WKB approximation
in the semi-classical expansion:
\[
S\left[\phi\right]=S_{0}+\hbar S_{1}+\hbar^{2}S_{2}+\ldots.
\]
The higher order terms can be systematically determined from the Schroedinger
equation. However beyond the leading classical approximation in general
the higher order terms need not be integrals of local densities. Hence
beyond the classical approximation it is unclear whether $\dot{P}_{l}|_{{\rm drift}}$
can be written in terms of $P_{l}$.

The derivation of the diffusion term requires a different assumption.
We need to get the diffusion term of eqn. (\ref{eq:staro}) from the
expression in the second and third lines of (\ref{eq:Pldot}), i.e.
from 
\begin{align}
-\dot{\Lambda}\int\prod_{{\bf k}}d\phi\left({\bf k}\right)\left(\int d^{3}k'\frac{\delta}{\delta\phi_{l}({\bf k}')}\delta\left(\Lambda-k'\right)\phi({\bf k}')\delta\left(\phi_{l}({\bf k})-\theta\left(\Lambda(t)-k\right)\phi({\bf k})\right)\right)\nonumber \\
<\left\{ \phi\left({\bf k}\right)\right\} |\rho|\left\{ \phi\left({\bf k}\right)\right\} >\\
=-\dot{\Lambda}\int d^{3}x\frac{\delta}{\delta\phi_{l}\left({\bf x}\right)}\int\frac{d^{3}k'}{(2\pi)^{3}}e^{i{\bf k}'\cdot{\bf x}}\int\prod_{{\bf k}}d\phi\left({\bf k}\right)\delta\left(\Lambda-k'\right)\phi({\bf k'})\delta\left(\phi_{l}({\bf k})-\theta\left(\Lambda(t)-k\right)\phi({\bf k})\right)\nonumber \\
P\left[\left\{ \phi\left({\bf k}\right)\right\} ,t\right].\label{eq:diff1}
\end{align}
Define $<F[\phi]>:=\int\prod_{{\bf k}}d\phi({\bf k})F[\phi]P(\phi)$.
Then \textit{if} one can justify using the Novikov identity(\ref{eq:Novikov})
we have for the expression after the exponential in (\ref{eq:diff1})
\begin{align}
\delta\left(\Lambda-k'\right) & <\phi({\bf k}'))\prod_{{\bf k}}\delta\left(\phi_{l}({\bf k})-\theta\left(\Lambda(t)-k\right)\phi({\bf k})\right)>=\nonumber \\
 & \delta\left(\Lambda-k'\right)\int_{k''\le\Lambda}d^{3}k''<\phi({\bf k}')\phi({\bf k}'')><\frac{\delta}{\delta\phi({\bf k''})}\prod_{{\bf k}}\delta\left(\phi_{l}({\bf k})-\theta\left(\Lambda(t)-k\right)\phi({\bf k})\right)>.\label{eq:Novikov2}
\end{align}
The last factor may be rewritten as follows;

\begin{align*}
\int\left[d\phi\left({\bf k}\right)\frac{\delta}{\delta\phi({\bf k''})}\prod_{{\bf k}}\delta\left(\phi_{l}({\bf k})-\theta\left(\Lambda(t)-k\right)\phi({\bf k})\right)\right]P\left[\left\{ \phi\left({\bf k}\right)\right\} ,t\right]\\
=-\int\left[\prod_{{\bf k},k\le\Lambda}d\phi\left({\bf k}\right)\frac{\delta}{\delta\phi_{l}({\bf k''})}\prod_{{\bf k}}\delta\left(\phi_{l}({\bf k})-\phi({\bf k})\right)\right]\int\prod_{{\bf k},k>\Lambda}d\phi\left({\bf k}\right) & P\left[\left\{ \phi\left({\bf k}\right)\right\} ,t\right]\\
=\int\left[\prod_{{\bf k},k\le\Lambda}d\phi\left({\bf k}\right)\prod_{{\bf k}}\delta\left(\phi_{l}({\bf k})-\phi({\bf k})\right)\right]\frac{\delta}{\delta\phi_{l}({\bf k''})} & P_{l}\left[\left\{ \phi_{l}\left({\bf k}\right)\right\} ,t\right]\\
=\frac{\delta}{\delta\phi_{l}({\bf k''})} & P_{l}\left[\left\{ \phi_{l}\left({\bf k}\right)\right\} ,t\right].
\end{align*}
Hence the diffusion term (\ref{eq:diff1}) becomes 

\begin{align}
\dot{P_{l}}\left[\{\phi_{l}({\bf k}):k\le\Lambda\},t\right]\vert_{{\rm diff}} & =\dot{\Lambda}\int d^{3}x\frac{\delta}{\delta\phi_{l}\left({\bf x}\right)}\int\frac{d^{3}k'}{(2\pi)^{3}}e^{i{\bf k}'\cdot{\bf x}}\nonumber \\
\delta\left(\Lambda-k'\right)\int d^{3}k''\theta\left(\Lambda-k''\right)<\phi({\bf k}')\phi({\bf k}'')> & \frac{\delta}{\delta\phi_{l}({\bf k''})}P_{l}\left[\{\phi_{l}({\bf k}):k\le\Lambda\},t\right]\label{eq:diff2}
\end{align}

The problem with using the Novikov identity is that its derivation
assumes Gaussian statistics. In Starobinsky's derivation discussed
above Gaussian statistics (essentially assuming that the UV modes
with $k\ge\Lambda$ are non-interacting) are used. The low energy
modes are supposed to satisfy the field equation with a potential.
In fact this implies that one treats these two sets of modes differently,
even though one applies (evolution in the full potential) to modes
even infinitesimally smaller than $\Lambda$, whilst the other (the
Gaussian approximation) to those infinitesimally larger than $\Lambda$.

However because of the delta function $\delta\left(\Lambda-k'\right)$
in the above expressions one actually needs to assume only that correlators
of $\phi({\bf k},k=\Lambda)$ with products of $\phi({\bf k},k\le\Lambda)$
(which occur in a power series expansion of $\delta\left(\phi_{l}({\bf k})-\theta\left(\Lambda(t)-k\right)\phi({\bf k})\right)$
satisfy a Wick's theorem like relation. In other words we only need
to assume that (taking the mode with $k=\Lambda$ to be a putative
UV mode),
\begin{align}
<\phi\left({\bf k}.k\ge\Lambda\right),\prod_{i}\phi\left({\bf k}_{i},k_{i}\le\Lambda\right)> & =\sum_{j}<\phi\left({\bf k}.k\ge\Lambda\right)\phi\left({\bf k}_{j},k_{j}\le\Lambda\right)>\nonumber \\
 & <\frac{\delta}{\delta\phi\left({\bf k}_{j}\right)}\prod_{i}\phi\left({\bf k}_{i},k_{i}\le\Lambda\right)>.\label{eq:corr1}
\end{align}
So for any smooth functional $F\left[\phi\right]$ we have
\begin{align}
<\phi\left({\bf k}.k\ge\Lambda\right),F\left[\phi\right]> & =\sum_{j}<\phi\left({\bf k}.k\ge\Lambda\right)\phi\left({\bf k}_{j}\right)>\nonumber \\
 & <\frac{\delta}{\delta\phi\left({\bf k}_{j}\right)}F\left[\left\{ \phi\left({\bf k}\right)\right\} \right]>\label{eq:corr2}
\end{align}
The assumption is that the correlation between UV modes (including
the mode at the cutoff) is (approximately) Gaussian whilst no such
assumption is made for the IR modes. In other words one need not assume
that the second factor in the RHS's of the two equations (\ref{eq:corr1})(\ref{eq:corr2})
is an Gaussian expectation value. 

Let us elaborate on this. Writing $\phi_{<}=\{\phi({\bf k},k<\Lambda)\}$
(which becomes $\phi_{l}$ inside the functional integral in (\ref{eq:diff1}))
and $\phi_{>}=\{\phi({\bf k},k\ge\Lambda)\}$ so $\phi=\phi_{<}\oplus\phi_{>}$,
we may write 
\begin{equation}
P\left[\phi\right]=\frac{1}{N'}e^{-S\left[\phi\right]},\label{eq:P-S}
\end{equation}
where $N'$ is a normalization constant designed to make the integral
of $P$ normalized equal to unity\footnote{The functional $S$ can be computed using standard techniques given
a Hamiltonian for the scalar field in the FRW background.}. Now we make the crucial assumption that $S\left(\phi\right)=S\left(\phi_{<}\oplus\phi_{>}\right)$
can be expanded in powers of $\phi_{>}$ and that inside the $\phi$
functional integral this expansion can be truncated at quadratic order.
So we have
\begin{equation}
P\left\{ \phi\right\} =\frac{1}{N'}e^{-S\left[\phi_{<}\right]}e^{-\left\{ \phi_{>}.S'\left[\phi_{<}\right]+\frac{1}{2}\phi_{>}.S''\left[\phi_{<}\right].\phi_{>}+\ldots\right\} }\label{eq:P-S1}
\end{equation}
The reduced (diagonal) density matrix/probability in this approximation
is
\begin{align}
P_{l}\left\{ \phi_{<}\right\}  & =\frac{1}{N'}\int\prod_{{\bf k\ge\Lambda}}d\phi\left({\bf k}\right)e^{-S\left[\phi\right]}\nonumber \\
 & =\frac{1}{N'}e^{-S\left[\phi_{<}\right]}\int\prod d\phi_{>}\left({\bf k}\right)e^{-\left\{ \phi_{>}.S'\left[\phi_{<}\right]+\frac{1}{2}\phi_{>}.S''\left[\phi_{<}\right].\phi_{>}+\ldots\right\} }\nonumber \\
 & \simeq\frac{1}{N}e^{-S\left[\phi_{<}\right]}e^{-\left\{ \frac{1}{2}S'\left[\phi_{<}\right].S''\left[\phi_{<}\right]^{-1}.S'\left[\phi_{<}\right]\right\} }.\label{eq:Plphi<}
\end{align}
Hence we have\footnote{The rather schematic notation used here needs some clarification.
Thus $S[\phi=\phi_{<}\oplus\phi_{>}]=S[\{\phi({\bf k}|k<\Lambda\}\{\phi({\bf k}|k>\Lambda\}].$$S[\phi_{<}]=S[\phi]_{\phi_{>}=0},\,\phi_{>}.S'\left[\phi_{<}\right]=\int_{k}\phi_{>}({\bf k)}\frac{\delta S[\phi]}{\delta\phi_{>}({\bf k)}}\vert_{\phi_{>}=0},\,\phi_{>}.S''\left[\phi_{<}\right].\phi_{>}=\int_{k}\int_{{\bf k'}}\phi_{>}({\bf k)\frac{S[\phi]}{\delta\phi_{>}({\bf k})\delta\phi_{>}({\bf k}')}\vert_{\phi_{>}=0}\phi_{>}\left({\bf k}'\right)}$,
etc.} 
\begin{align}
<\phi_{>}F[\phi_{<}+\phi_{>}]> & =-\int\left[d\phi_{<}\right]\frac{1}{N}e^{-S\left[\phi_{<}\right]}\frac{\delta}{\delta S'\left[\phi_{<}\right]}.F\left[\phi_{<}-\frac{\delta}{\delta S'\left[\phi_{<}\right]}\right]\nonumber \\
 & \int[d\phi_{>}]e^{-\left\{ \phi_{>}.S'\left[\phi_{<}\right]+\frac{1}{2}\phi_{>}.S''\left[\phi_{<}\right].\phi_{>}+\ldots\right\} }\\
 & =-\int\left[d\phi_{<}\right]\frac{1}{N}e^{-S\left[\phi_{<}\right]}\frac{\delta}{\delta S'\left[\phi_{<}\right]}.F\left[\phi_{<}-\frac{\delta}{\delta S'\left[\phi_{<}\right]}\right]e^{-\left\{ \frac{1}{2}S'\left[\phi_{<}\right].S''\left[\phi_{<}\right]^{-1}.S'\left[\phi_{<}\right]\right\} }.\label{eq:<phiF>}
\end{align}
This is essentially a form of Wick's theorem for correlations of $\phi_{>}$
in the background of $\phi_{<}$. The formal expansion of the factor
$F\left[\phi_{<}-\frac{\delta}{\delta S'\left[\phi_{<}\right]}\right]$
gives an infinite sum of terms like (\ref{eq:corr1}). This justifies
eqn. (\ref{eq:corr2}) and hence eqn. (\ref{eq:Novikov2}). However
unlike in the case of the purely Gaussian Novikov identity used in
getting the Fokker-Planck eqn from the Langevin eqn in section 1 of
this paper, here the two point correlation functions are evaluated
in the background of the IR modes:
\begin{equation}
<\phi_{>}({\bf k})\phi_{>}({\bf k}')>_{c}=\left[\frac{S[\phi]}{\delta\phi_{>}({\bf k})\delta\phi_{>}({\bf k}')}\vert_{\phi_{>}=0}\right]^{-1},\label{eq:corrbackground}
\end{equation}
where we have imposed $S'\left[\phi_{<}\right]_{\phi_{>}=0}=\frac{\delta S}{\delta\phi}\vert_{\phi_{>}=0}=0$
after differentiating with respect to it. That means requiring that
$\phi_{>}=0$, is a solution of its equation of motion which is true
only if we ignore a linear coupling of $\phi_{>}$ to products of
$\phi_{<}$. This is equivalent to putting $<\phi_{>}>=0$ as is required
in Starobinsky's argument since $\phi_{>}$ is a linear combination
of creation and annihilation operators (see eqn. (\ref{eq:phik})). 

Unless one take $\epsilon\rightarrow0$ this two point function is
not proportional to $\delta({\bf k}+{\bf k'})$ since the background
IR field is not homogeneous, and hence there is no translational invariance.

With this Gaussian truncation assumption for the UV modes, the diffusion
term becomes eqn. (\ref{eq:diff2}) i.e.
\begin{align*}
\dot{P_{l}}\left[\{\phi_{l}({\bf k}):k\le\Lambda\},t\right]\vert_{{\rm diff}} & =\dot{\Lambda}\int d^{3}x\frac{\delta}{\delta\phi_{l}\left({\bf x}\right)}\int\frac{d^{3}k'}{(2\pi)^{3}}e^{i{\bf k}'\cdot{\bf x}}\\
 & \delta\left(\Lambda-k'\right)\int d^{3}k''\theta\left(\Lambda-k''\right)<\phi({\bf k}')\phi({\bf k}'')>\frac{\delta}{\delta\phi_{l}({\bf k''})}P_{l}\left[\{\phi_{l}({\bf k}):k\le\Lambda\},t\right].
\end{align*}

To get the diffusion term in the Starobinsky equation from this, one
needs again to take $\epsilon\ll1$ as in the derivation of the drift
term. Using the two point function at the scale $\Lambda$ (assuming
that in this $\epsilon\ll1$ regime the background is translation
invariant),
\begin{equation}
<\phi({\bf k})\phi({\bf k'})>=\left(2\pi\right)^{3}\delta\left({\bf k+}{\bf k'}\right)\frac{H^{2}}{2k^{3}},\label{eq:2point}
\end{equation}
we may rewrite the RHS of as
\begin{align}
\frac{H^{3}}{2\Lambda^{2}}\int d^{3}x\frac{\delta}{\delta\phi_{l}\left({\bf x}\right)}\int d^{3}x'\frac{\delta}{\delta\phi_{l}\left({\bf x'}\right)}\int\frac{d^{3}k'}{\left(2\pi\right)^{3}}e^{i{\bf k'}\cdot{\bf \left(x-{\bf x}'\right)}}\delta\left(\Lambda-k'\right)\theta\left(\Lambda-k'\right)P_{l}\left[\{\phi_{l}({\bf k})\}:k\le\Lambda\},t\right],\label{eq:diff-3}
\end{align}
where we used $\frac{\dot{\Lambda}}{\Lambda}=H$. The sum of this
term and the drift term eqn. (\ref{eq:drift-1}) then gives our final
expression for the time rate of change of the (diagonal element) of
the reduced density matrix:
\begin{align}
\dot{P}_{l}[\phi_{l},t] & =\dot{P_{l}}\left[\phi_{l},t\right]\vert_{{\rm drift}}+\dot{P_{l}}\left[\phi_{l},t\right]\vert_{{\rm diff}}\nonumber \\
 & =\frac{1}{3H}\int d^{3}x'\frac{\delta}{\delta\phi_{l}\left({\bf x'}\right)}\int\frac{d^{3}k'}{\left(2\pi\right)^{3}}e^{i{\bf k'}.{\bf x}'}\theta\left(\Lambda(t)-k'\right)\left(\frac{{\bf k'}^{2}}{a^{2}}\phi\left({\bf k'}\right)+\int d^{3}x\frac{dV}{d\phi_{l}({\bf x})}e^{-i{\bf k'}.{\bf x}}\right)P_{l}\left[\phi_{l},t\right]\nonumber \\
 & +\frac{H^{3}}{8\pi^{2}}\int d^{3}x\frac{\delta}{\delta\phi_{l}\left({\bf x}\right)}\int d^{3}x'\frac{\delta}{\delta\phi_{l}\left({\bf x'}\right)}\frac{\sin\left(\Lambda|{\bf x}-{\bf x}'|\right)}{\Lambda|{\bf x}-{\bf x}'|}P_{l}\left[\phi,t\right]\label{eq:Pldottotal}
\end{align}
Note that in the last line we again used $\theta(0)=1/2$. This is
our final expression for the time rate of change of the reduced probability
density $P_{l}\left[\{\phi_{l}({\bf k})\}:k\le\Lambda\},t\right]$.

Let us recapitulate the assumptions that went into this derivation.
In deriving the drift term we used the leading WKB approximation to
the wave functional so that we could use $\frac{\partial}{\partial\phi({\bf x)}}S_{{\rm cl}}=a^{3}\pi_{{\rm cl}}\left({\bf x}\right)$
(see line above eqn. (\ref{eq:Pdot})). In deriving the diffusion
term we approximated the functional integral for $P_{l}$ by working
to quadratic order in the ``UV modes'' in the expansion of $S$
in the background of the IR modes (see (\ref{eq:P-S1})). However
we have not taken the strict $\epsilon\rightarrow0$ limit.

If one is to discuss issues beyond perturbation theory such as formation
of primordial black holes etc. one would have to solve the above equation.
Unfortunately it is far from obvious how to do that. What is effectively
done in the literature is to go to the regime $\epsilon\ll1$ and
ignore the $k$ dependences in this formula. Let us define the expression
for the potential in the first term on the RHS of (\ref{eq:Pldottotal})
as 
\begin{equation}
\int\frac{d^{3}k'}{\left(2\pi\right)^{3}}e^{i{\bf k'}.{\bf x}'}\theta\left(\Lambda(t)-k'\right)\left(\int d^{3}x\frac{dV}{d\phi_{l}({\bf x})}e^{i{\bf k'}.{\bf x}}\right):=V'|_{\Lambda}\label{eq:VLambda}
\end{equation}
Write (dropping the subscript $l$ momentarily)
\begin{equation}
\phi({\bf x},t)=\phi_{0}\left(t\right)+\delta\phi\left({\bf x},t\right)\label{eq:phixexpansion}
\end{equation}
where the first term is the FRW background value and the second the
small fluctuations around it. The Fourier transform reads (to avoid
confusion we wrote $\tilde{\phi}$ to indicate the Fourier transform),
\begin{equation}
\tilde{\phi}({\bf k},t)=\int d^{3}k\phi({\bf x},t)e^{-i{\bf k}.{\bf x}}=\left(2\pi\right)^{3}\delta\left({\bf k}\right)\phi_{0}\left(t\right)+\tilde{\delta\phi}\left({\bf k},t\right)\label{eq:phikexpansion}
\end{equation}
Using these in \ref{eq:VLambda} we have
\begin{align}
V'|_{\Lambda} & =\int\frac{d^{3}k'}{\left(2\pi\right)^{3}}e^{i{\bf k'}.{\bf x}'}\theta\left(\Lambda(t)-k'\right)\left\{ V'\left(\phi_{l0}\left(t\right)\right)\left(2\pi\right)^{3}\delta^{3}\left({\bf k}'\right)+V''\left(\phi_{l0}\left(t\right)\right)\tilde{\delta\phi}\left({\bf k},t\right)+\ldots\right\} \nonumber \\
 & =V'\left(\phi_{0}\left(t\right)\right)+O\left(\epsilon^{3}\right)=\left(2\pi\right)^{3}\frac{dV\left(\phi_{0}\left(t\right)\right)}{d\tilde{\phi}_{l}\left({\bf k=}0,t\right)}+O\left(\epsilon^{3}\right)\label{eq:V'expansion}
\end{align}
In the last line above we've used the fact that except for the first
term in the curly brackets in the previous line, the rest is non-
singular and so acquires a factor $O(\epsilon^{3})$from the $k'$
integration. 

So we have from (\ref{eq:Pldottotal}) the result

\begin{align}
\dot{P}_{l}[\phi_{l},t]|_{{\rm drift}} & =\frac{1}{3H}\int d^{3}x'\frac{\delta}{\delta\phi_{l}\left({\bf x'}\right)}\left(\left(2\pi\right)^{3}\frac{dV\left(\phi_{0}\left(t\right)\right)}{d\tilde{\phi}_{l}\left({\bf k=}0,t\right)}\right)P_{l}\left[\phi_{l0},t\right]+O\left(\epsilon^{3}\right)\nonumber \\
 & =\frac{1}{3H}\left(2\pi\right)^{3}\frac{d}{d\tilde{\phi}_{l}\left({\bf k=}0,t\right)}\left(2\pi\right)^{3}\frac{dV\left(\phi_{0}\left(t\right)\right)}{d\tilde{\phi}_{l}\left({\bf k=}0,t\right)}P_{l}\left[\phi_{l0},t\right]+O\left(\epsilon^{3}\right)\label{eq:driftk=00003D0}
\end{align}

Similarly for the diffusion term we have
\begin{align}
\dot{P_{l}}\left[\phi_{l0},t\right]\vert_{{\rm diff}} & =\frac{H^{3}}{8\pi^{2}}\int d^{3}x\frac{\delta}{\delta\phi_{l}\left({\bf x}\right)}\int d^{3}x'\frac{\delta}{\delta\phi_{l}\left({\bf x'}\right)}\frac{\sin\left(\Lambda|{\bf x}-{\bf x}'|\right)}{\Lambda|{\bf x}-{\bf x}'|}P_{l}\left[\{\phi_{l}({\bf k})\}:k\le\Lambda\},t,t\right]\nonumber \\
 & \simeq\frac{H^{3}}{8\pi^{2}}\int d^{3}x'\frac{\delta}{\delta\phi_{l}\left({\bf x'}\right)}\int d^{3}x\frac{\delta}{\delta\phi_{l}\left({\bf x}\right)}P_{l}\left[\phi_{l0},t\right]+O\left(\epsilon^{2}\right)\nonumber \\
 & ==\frac{H^{3}}{8\pi^{2}}\left(2\pi\right)^{3}\frac{d}{d\tilde{\phi}_{l}\left({\bf k=}0,t\right)}\left(2\pi\right)^{3}\frac{d}{d\tilde{\phi}_{l}\left({\bf k=}0,t\right)}P_{l}\left[\phi_{l0},t\right]+O\left(\epsilon^{2}\right).\label{eq:diffk=00003D0}
\end{align}

Combining this with the drift term we get (after identifying $\tilde{\phi}_{l}\left({\bf k=}0,t\right)=\left(2\pi\right)^{3}\phi_{l0}$
and dropping $O\left(\epsilon^{2}\right)$ terms), the Starobinsky
equation,
\begin{equation}
\dot{P}_{l}\left[\phi_{l0},t\right]=\left\{ \frac{\partial}{\partial\phi_{l0}}\left(\frac{1}{3H}\frac{dV}{d\phi_{l0}}\right)+\frac{1}{8\pi^{2}}H^{3}\frac{\partial^{2}}{\partial\phi_{l0}^{2}}\right\} P_{l}\left[\phi_{l0},t\right].\label{eq:Staro-1}
\end{equation}

What is obtained from the Fokker-Planck equation (see the review in
section (\ref{sec:Cosmology---Starobinsky's})) is the one point distribution.
This may be obtained from this QFT argument, by (functionally) integrating
the equation (\ref{eq:Pldottotal}) over $\phi_{l}$ after inserting
$\delta\left(\phi_{l}({\bf x_{1})}-\phi_{1}\right)$ and taking the
$\epsilon\rightarrow0$ limit. So we have (defining $\rho_{{\rm S}}:=<\delta\left(\phi_{l}({\bf x_{1})}-\phi_{1}\right)>=\int[d\phi_{l}]P_{l}\left[\phi_{l},t\right]\delta\left(\phi_{l}({\bf x_{1})}-\phi_{1}\right)$)
\begin{equation}
\dot{\rho}_{{\rm S}}\left[\phi_{1},t\right]=\left\{ \frac{\partial}{\partial\phi_{1}}\left(\frac{1}{3H}\frac{dV}{d\phi_{1}}\right)+\frac{1}{8\pi^{2}}H^{3}\frac{\partial^{2}}{\partial\phi_{1}^{2}}\right\} \rho_{{\rm S}}\left[\phi_{1},t\right]\label{eq:Staro-3}
\end{equation}

\section{Conclusions}

Given the assumptions discussed, above, we have a QFT derivation of
the stochastic equation for the zero mode. However it is unclear to
us how one could justify a systematic expansion once one goes beyond
the zero mode. The reason is the peculiar nature of the assumption
in which the IR modes are effectively supposed to undergo classical
evolution while being perturbed at just the Gaussian level by the
UV modes\footnote{All recent attempts to derive this equation from QFT that we are aware
of \citep{Gorbenko:2019rza,Cespedes:2023aal}\citep{Green:2025hmo,Li:2025azq}
and references therein, make a similar assumption though it is not
always explicitly stated!}. While this is valid for the zero mode since it is a background field
that should have the same space-time symmetries as the FRW metric,
the inhomogeneous fluctuations are supposed to be small deviations
from this background. This justifies the treatment of all modes with
$k\ne0$ as small fluctuations and thus the Gaussian approximation
in which they are computed.But the separation between the IR and UV,
is according to much of the literature (going back to the original
works), seems to apply at a $\Lambda=\epsilon aH$, $\epsilon\ll1$
but non-zero.The problem is that except for the zero mode, the separation
between IR modes $k<\Lambda$ (say just below the cutoff) and the
UV modes $k>\Lambda$ (say just above the cutoff) is purely artificial
and there is no reason to treat them differently. 

One issue has to do with the derivation of the so-called drift term,
i.e. the classical motion of the IR modes. The classical equation
for a mode ${\bf k}$ of the scalar field is (in the slow role approximation)
is,
\[
3H\dot{\phi}\left({\bf k}\right)+\frac{{\bf k^{2}}}{a^{2}}\phi({\bf k)}-\int d^{3}xe^{-i{\bf k}\cdot{\bf x}}\frac{dV}{d\phi}=0.
\]
Let us specialize to the potential which has been commonly used in
the literature on this subject, namely $V=\frac{\lambda}{4}\phi^{4}$.
Evaluating the third term on the LHS above we get
\begin{align}
\lambda\int d^{3}xe^{-i{\bf k}\cdot{\bf x}}\int\frac{d^{3}k_{1}}{\left(2\pi\right)^{3}}e^{i{\bf k_{1}}\cdot{\bf x}}\phi\left({\bf k}_{1}\right)\int\frac{d^{3}k_{2}}{\left(2\pi\right)^{3}}e^{i{\bf k_{2}}\cdot{\bf x}}\phi\left({\bf k}_{2}\right)\int\frac{d^{3}k_{3}}{\left(2\pi\right)^{3}}e^{i{\bf k_{3}}\cdot{\bf x}}\phi\left({\bf k}_{3}\right)\nonumber \\
=\lambda\left(2\pi\right)^{-6}\int d^{3}k_{1}\int d^{3}k_{2}\phi\left({\bf k}_{1}\right)\phi\left({\bf k}_{2}\right)\phi\left({\bf k-k_{1}-k_{2}}\right)\label{eq:momspacedV}
\end{align}
The problem is that even if ${\bf k}$ is restricted to the IR (i.e.
$k<\epsilon aH)$the $k_{1},k_{2}$ integrals roam over all values.
Using the split $\phi=\phi_{<}\oplus\phi_{>}$ with $\phi_{<}:=\left\{ \phi\left({\bf k}\right)\theta\left(\Lambda-k\right)\right\} $
the above integral becomes (schematically) the sum of three terms,
\begin{equation}
\lambda\left(2\pi\right)^{-6}\int d^{3}k_{1}\int d^{3}k_{2}\left(\phi_{<}^{3}+3\phi_{<}^{2}\phi_{>}+3\phi_{<}\phi_{>}^{2}+\phi_{>}^{3}\right)\label{eq:IRUVsplit}
\end{equation}
If we regard the set $\{\phi_{<}\}$ as the system and the set $\text{\ensuremath{\left\{  \phi_{>}\right\} } }$
as the environment, the first term is the purely system interaction,
the second and third the system environment interactions, and the
last the purely environment interaction. However in the literature
in deriving the drift term it is effectively assumed that one can
ignore the last three terms in the integrand of (\ref{eq:IRUVsplit}).
This assumption goes back to the original works, see for example eqn.
9 of \citep{Starobinsky:1994bd}. There the system is defined by the
coarse grained field $\phi_{<}=\bar{\phi}$, defined as ``the field
$\phi$ averaged over a constant $physical$ three-dimensional volume
slightly larger than the volume inside the event horizon.'' Then
equation 9 of this reference reads
\begin{equation}
\dot{\bar{\phi}}=-\frac{1}{3H}V'\left(\bar{\phi}\right)+f\left({\bf x},t\right).\label{eq:staroeofm}
\end{equation}
Here $f$ is linear in $\phi_{>}$. There are two problems here. The
first is that what one gets from averaging the equation of motion
for $\phi$ is $\overline{\frac{dV}{d\phi}}$ not $\frac{dV\left(\bar{\phi}\right)}{d\bar{\phi}}$.
Equating the two is tantamount to ignoring the last three terms of
eqn. (\ref{eq:IRUVsplit}). The second is the treatment of the UV
term as a Gaussian random field. It is unclear how this can be justified
since the coupling of the UV modes to each other and to the IR modes
is determined by the same coupling as the self coupling of the IR
modes.

The only consistent assumption is that since we are in a homogeneous
isotropic background (i.e. in a FRW universe) $all$ non-zero modes
are to be treated as small fluctuations around the zero mode. In other
words the stochastic equation strictly applies only to the zero mode
and we need to take $\phi_{<}=\phi({\bf k}=0)$ and $\phi_{>}=\{\phi\left({\bf k}|k>0\right)\}$.

The derivation of the diffusion term does not depend on the potential.
However there the problem is that while the magnitude of the IR modes
$\phi\{{\bf k}|k<\Lambda\}$is unrestricted, modes with wave numbers
at and above $\Lambda$ are supposed to be small so that they can
be treated in a Gaussian approximation (see the discussion above eqn.
(\ref{eq:P-S1})). This mismatch between the treatment of modes just
above and just below the cutoff seems hard to justify unless the IR
mode is just the zero mode as emphasized above. 

While we have given a particular derivation of the Starobinsky equation,
as far as we can see all other derivations (based on Schwinger-Keldysh
path integrals RG equations etc.), essentially depend on these same
assumptions. Thus it is unclear to us whether there is a clean derivation
of this important equation which is valid for all IR modes (i.e. for
non zero $\epsilon$), and not just the zero mode, with a systematic
way of computing corrections.

This issue is important since this equation has been used to argue
for non-perturbative effects that might affect the tail of the distribution
of CMB modes, and may give the probability to have large but rare
(inhomogeneous) fluctuations that could collapse to form primordial
blackholes.

\section{Acknowledgments }

I wish to thank Sebastian Cespedes and Fernando Quevedo for discussions.

\section*{Appendix }

Since our discussion relied on the framework introduced in reference
\citep{Gorbenko:2019rza}, it behooves us to elucidate where we differ
from that paper. 

\paragraph{Expectation values in the reduced system}

The first difference is in the introduction in that paper of a definition
for $<{\cal O}\left[\phi\right]>_{\phi_{l}}$ (see equation (4.15)
and the line above it $\phi_{s}=\phi_{>}$)
\begin{equation}
<{\cal O}\left[\phi\right]>_{\phi_{l}}P_{l}\left[\phi_{l},t\right]\equiv\int{\cal D}\phi_{s}{\cal O}\left[\phi\right]P\left[\phi,t\right].\label{eq:G-S}
\end{equation}
But this amounts to defining .$<{\cal O}\left[\phi\right]>_{\phi_{l}}$
by dividing and multiplying by $P_{l}\left[\phi_{l},t\right]$ a functional
integral of the operator ${\cal O}$ against the unreduced density
matrix (or probability density). The problem is that unless ${\cal O}\left[\phi\right]$
is independent of $\phi_{s}$ (i.e. the short modes with $k>\Lambda$),
this expectation is not independent of $P\left[\phi_{l}\oplus\phi_{s}\right].$
This is why we had to replace (see the discussion around eqns (\ref{eq:Pdot})
and (\ref{eq:Pdot})) $\pi$ by $\pi_{{\rm cl}}$. Without taking
this classical limit we do not see how to get an expression that just
involves the reduced density matrix.

\paragraph*{Note on window functions}

A second major difference is that we have throughout our discussion
used a hard cutoff i.e. separating the IR and the UV modes by $k\le\Lambda$
and $k>\Lambda$ in contrast to \citep{Gorbenko:2019rza} where a
smooth window function of finite width $\delta$ is used. However
the expressions for physical observables then depend on the arbitrary
window width $\delta$. Furthermore the window functions are effectively
defined as a smoothing out of distributions such as the step function
and the delta function, so they have essential singularities at the
point $\delta=0$ and a Taylor expan sion in $\delta$ would not be
valid. Let us elaborate on this. 

Consider the representation of a smoothed out step function,(in order
to avoid confusion with the Dirac delta function we replaced $\delta$
in \citep{Gorbenko:2019rza} by $\sigma$).
\begin{equation}
\theta_{\sigma}\left(x\right)=\begin{cases}
\frac{1}{1+e^{-x/\sigma}} & x>0\\
\frac{1}{2} & x=0\\
\frac{e^{x/\sigma}}{e^{x/\sigma}+1} & x<0
\end{cases}\label{eq:stepdelta}
\end{equation}
Clearly we have $\theta_{\sigma}\left(x\rightarrow\infty\right)\rightarrow1$,
and $\theta_{\sigma}\left(x\rightarrow-\infty\right)\rightarrow0$.
Also $\lim_{\sigma\rightarrow0}\theta_{\sigma}\left(x\right)=\theta\left(x\right)$
with $\theta\left(0\right)=\frac{1}{2}$. This is effectively a window
function that we could have used instead of the step function $\theta\left(x\right)$.
However to get our final result we would nevertheless have needed
to take the limit$\sigma\rightarrow0$.

Furthermore we have with $F\left(x\right)$ being any test function,
i.e. one with compact  or rapidly decreasing support,\footnote{Actually it is enough in the relation below to integrate over a non-zero
interval around $x=0$, since $\int_{-\epsilon}^{\epsilon}dx\left(\frac{d}{dx}\theta_{\sigma}\right)F(x)=\left[\theta_{\sigma}(x)F(x)\right]_{-\epsilon}^{\epsilon}-\int_{-\epsilon}^{\epsilon}dx\theta_{\sigma}(x)F'(x)$.
So $\lim_{\sigma\rightarrow0}\int_{-\epsilon}^{\epsilon}dx\left(\frac{d}{dx}\theta_{\sigma}\right)F(x)=F\left(\epsilon\right)-\left(F\left(\epsilon\right)-F\left(0\right)\right)=F\left(0\right)$.} when $x\rightarrow\pm\infty$,
\begin{align*}
\lim_{\sigma\rightarrow0}\int_{-\infty}^{\infty}dx\left(\frac{d}{dx}\theta_{\sigma}\right)F(x) & =-\lim_{\sigma\rightarrow0}\int_{-\infty}^{\infty}dx\theta_{\sigma}\frac{d}{dx}F(x)\\
 & =-\lim_{\sigma\rightarrow0}\int_{-\infty}^{\infty}dx\frac{1}{1+e^{-x/\sigma}}\frac{dF(x)}{dx}\\
 & =-\int_{0}^{\infty}dx\frac{dF(x)}{dx}=F(0)
\end{align*}
So the corresponding representation of the delta function is
\[
\delta_{\sigma}(x)=\frac{d}{dx}\theta_{\sigma}\left(x\right),\,{\rm with\,\lim_{\sigma\rightarrow0}}\delta_{\sigma}(x)=\delta(x).
\]

The point is that these smooth representations of the step and delta
functions have an essential singularity at $\sigma=0$ and hence have
no Taylor expansion around this point. One could however expand in
exponentials so
\begin{align*}
\theta_{\sigma}\left(x\right) & =\left(1+e^{-x/\sigma}\right)^{-1}=1-e^{-x/\sigma}+e^{-2x/\sigma}+\ldots\,x>0\\
 & =\frac{e^{x/\sigma}}{e^{x/\sigma}+1}=e^{x/\sigma}\left(1-e^{x/\sigma}+e^{2x/\sigma}+\ldots\,\right)\,x<0.
\end{align*}
One can use these expansions inside an $x$ integral and argue that
the corrections to the exact step function in the integrand are exponentially
suppressed. However this obviously is not an expansion in $\sigma$.
Also even though the exact representation of this regularized step
function gives $\theta_{\sigma}(0)=\frac{1}{2}$, a finite truncation
of the expansion gives ambiguous values for this. In any case the
main point here is that calculating with this regularized step function
gives answers which are dependent on the size of the window, and so
are not physically meaningful.

Such representations do however serve to give definite values to potentially
ambiguous/undefined expressions such as $\theta(x)\delta(x)$. So
with the above representation we have,
\begin{align*}
\int_{-\infty}^{\infty}dx\theta_{\sigma}\left(x\right)\delta_{\sigma}(x)F(x) & =\frac{1}{2}\int_{-\infty}^{\infty}dx\frac{d}{dx}\left(\theta_{\sigma}\left(x\right)\right)^{2}F(x)\\
 & =-\frac{1}{2}\int_{-\infty}^{\infty}dx\left(\theta_{\sigma}\left(x\right)\right)^{2}F'\left(x\right)=-\frac{1}{2}\int_{-\infty}^{\infty}dx\left(1+e^{-x/\sigma}\right)^{-2}F'(x)\\
 & =-\frac{1}{2}\left[\int_{0}^{\infty}\left(1-2e^{-x/\sigma}+O\left(e^{-2x/\sigma}\right)\right)+\int_{-\infty}^{0}\left(e^{2x/\sigma}+O\left(e^{3x/\sigma}\right)\right)\right]F'(x)
\end{align*}
So we have,
\[
\lim_{\sigma\rightarrow0}\int_{-\infty}^{\infty}dx\theta_{\sigma}\left(x\right)\delta_{\sigma}(x)F(x)=\frac{1}{2}F(0),
\]
 thus justifying putting $\theta\left(x\right)\delta(x)=\frac{1}{2}\delta(x)$.

\bibliographystyle{apsrev}
\bibliography{myrefs}

\begin{thebibliography}{12}
\expandafter\ifx\csname natexlab\endcsname\relax\def\natexlab#1{#1}\fi
\expandafter\ifx\csname bibnamefont\endcsname\relax
  \def\bibnamefont#1{#1}\fi
\expandafter\ifx\csname bibfnamefont\endcsname\relax
  \def\bibfnamefont#1{#1}\fi
\expandafter\ifx\csname citenamefont\endcsname\relax
  \def\citenamefont#1{#1}\fi
\expandafter\ifx\csname url\endcsname\relax
  \def\url#1{\texttt{#1}}\fi
\expandafter\ifx\csname urlprefix\endcsname\relax\def\urlprefix{URL }\fi
\providecommand{\bibinfo}[2]{#2}
\providecommand{\eprint}[2][]{\url{#2}}

\bibitem[{\citenamefont{Starobinsky and Yokoyama}(1994)}]{Starobinsky:1994bd}
\bibinfo{author}{\bibfnamefont{A.~A.} \bibnamefont{Starobinsky}}
  \bibnamefont{and} \bibinfo{author}{\bibfnamefont{J.}~\bibnamefont{Yokoyama}},
  \bibinfo{journal}{Phys. Rev. D} \textbf{\bibinfo{volume}{50}},
  \bibinfo{pages}{6357} (\bibinfo{year}{1994}), \eprint{astro-ph/9407016}.

\bibitem[{\citenamefont{Vennin}(2020)}]{Vennin:2020kng}
\bibinfo{author}{\bibfnamefont{V.}~\bibnamefont{Vennin}}, Ph.D. thesis,
  \bibinfo{school}{AstroParticule et Cosmologie, France, U. Paris-Saclay}
  (\bibinfo{year}{2020}), \eprint{2009.08715}.

\bibitem[{\citenamefont{Calzetta and Hu}(2009)}]{Calzetta:2008iqa}
\bibinfo{author}{\bibfnamefont{E.~A.} \bibnamefont{Calzetta}} \bibnamefont{and}
  \bibinfo{author}{\bibfnamefont{B.-L.~B.} \bibnamefont{Hu}},
  \emph{\bibinfo{title}{{Nonequilibrium Quantum Field Theory}}}
  (\bibinfo{publisher}{Oxford University Press}, \bibinfo{year}{2009}), ISBN
  \bibinfo{isbn}{978-1-00-929003-6, 978-1-00-928998-6, 978-1-00-929002-9,
  978-0-511-42147-1, 978-0-521-64168-5}.

\bibitem[{\citenamefont{Burgess et~al.}(2015)\citenamefont{Burgess, Holman,
  Tasinato, and Williams}}]{Burgess:2014eoa}
\bibinfo{author}{\bibfnamefont{C.~P.} \bibnamefont{Burgess}},
  \bibinfo{author}{\bibfnamefont{R.}~\bibnamefont{Holman}},
  \bibinfo{author}{\bibfnamefont{G.}~\bibnamefont{Tasinato}}, \bibnamefont{and}
  \bibinfo{author}{\bibfnamefont{M.}~\bibnamefont{Williams}},
  \bibinfo{journal}{JHEP} \textbf{\bibinfo{volume}{03}}, \bibinfo{pages}{090}
  (\bibinfo{year}{2015}), \eprint{1408.5002}.

\bibitem[{\citenamefont{Gorbenko and Senatore}(2019)}]{Gorbenko:2019rza}
\bibinfo{author}{\bibfnamefont{V.}~\bibnamefont{Gorbenko}} \bibnamefont{and}
  \bibinfo{author}{\bibfnamefont{L.}~\bibnamefont{Senatore}}
  (\bibinfo{year}{2019}), \eprint{1911.00022}.

\bibitem[{\citenamefont{Baumgart and Sundrum}(2020)}]{Baumgart:2019clc}
\bibinfo{author}{\bibfnamefont{M.}~\bibnamefont{Baumgart}} \bibnamefont{and}
  \bibinfo{author}{\bibfnamefont{R.}~\bibnamefont{Sundrum}},
  \bibinfo{journal}{JHEP} \textbf{\bibinfo{volume}{07}}, \bibinfo{pages}{119}
  (\bibinfo{year}{2020}), \eprint{1912.09502}.

\bibitem[{\citenamefont{Li}(2026)}]{Li:2025azq}
\bibinfo{author}{\bibfnamefont{Y.-Z.} \bibnamefont{Li}},
  \bibinfo{journal}{Phys. Rev. Lett.} \textbf{\bibinfo{volume}{136}},
  \bibinfo{pages}{071501} (\bibinfo{year}{2026}), \eprint{2507.02070}.

\bibitem[{\citenamefont{C\'espedes et~al.}(2024)\citenamefont{C\'espedes,
  Davis, and Wang}}]{Cespedes:2023aal}
\bibinfo{author}{\bibfnamefont{S.}~\bibnamefont{C\'espedes}},
  \bibinfo{author}{\bibfnamefont{A.-C.} \bibnamefont{Davis}}, \bibnamefont{and}
  \bibinfo{author}{\bibfnamefont{D.-G.} \bibnamefont{Wang}},
  \bibinfo{journal}{JHEP} \textbf{\bibinfo{volume}{04}}, \bibinfo{pages}{004}
  (\bibinfo{year}{2024}), \eprint{2311.17990}.

\bibitem[{\citenamefont{Green and Gupta}(2025)}]{Green:2025hmo}
\bibinfo{author}{\bibfnamefont{D.}~\bibnamefont{Green}} \bibnamefont{and}
  \bibinfo{author}{\bibfnamefont{K.}~\bibnamefont{Gupta}}
  (\bibinfo{year}{2025}), \eprint{2512.13842}.

\bibitem[{\citenamefont{C{\'e}spedes and Colas}(2026)}]{Cespedes:2026fdp}
\bibinfo{author}{\bibfnamefont{S.}~\bibnamefont{C{\'e}spedes}}
  \bibnamefont{and} \bibinfo{author}{\bibfnamefont{T.}~\bibnamefont{Colas}}
  (\bibinfo{year}{2026}), \eprint{2605.11096}.

\bibitem[{\citenamefont{Burgess et~al.}(2016)\citenamefont{Burgess, Holman, and
  Tasinato}}]{Burgess:2015ajz}
\bibinfo{author}{\bibfnamefont{C.~P.} \bibnamefont{Burgess}},
  \bibinfo{author}{\bibfnamefont{R.}~\bibnamefont{Holman}}, \bibnamefont{and}
  \bibinfo{author}{\bibfnamefont{G.}~\bibnamefont{Tasinato}},
  \bibinfo{journal}{JHEP} \textbf{\bibinfo{volume}{01}}, \bibinfo{pages}{153}
  (\bibinfo{year}{2016}), \eprint{1512.00169}.

\bibitem[{\citenamefont{Cohen et~al.}(2021)\citenamefont{Cohen, Green,
  Premkumar, and Ridgway}}]{Cohen:2021fzf}
\bibinfo{author}{\bibfnamefont{T.}~\bibnamefont{Cohen}},
  \bibinfo{author}{\bibfnamefont{D.}~\bibnamefont{Green}},
  \bibinfo{author}{\bibfnamefont{A.}~\bibnamefont{Premkumar}},
  \bibnamefont{and} \bibinfo{author}{\bibfnamefont{A.}~\bibnamefont{Ridgway}},
  \bibinfo{journal}{JHEP} \textbf{\bibinfo{volume}{09}}, \bibinfo{pages}{159}
  (\bibinfo{year}{2021}), \eprint{2106.09728}.

\end{thebibliography}

\end{document}